\documentclass[letterpaper,journal]{IEEEtran}

\usepackage{amsmath,amsfonts}
\usepackage{algorithmic}
\usepackage{algorithm}
\usepackage{array}
\usepackage[caption=false,font=normalsize,labelfont=sf,textfont=sf]{subfig}
\usepackage{textcomp}
\usepackage{stfloats}
\usepackage{url}
\usepackage{verbatim}
\usepackage{graphicx}
\usepackage{cite}
\usepackage{xcolor}
\begin{document}

\title{Beyond Transmission Latency: Toward Low-Latency AI-Native ISAC with Efficient Inference}

\author{
Qiyang Guo,~\IEEEmembership{Student Member,~IEEE,}
Ruikang Zhong,~\IEEEmembership{Member,~IEEE,}
Weile Zhang,~\IEEEmembership{Senior Member,~IEEE,}
Xidong Mu,~\IEEEmembership{Member,~IEEE,}
and Hyundong Shin,~\IEEEmembership{Fellow,~IEEE}
\thanks{Qiyang Guo, Ruikang Zhong, and Weile Zhang are with the School of
Information and Communication Engineering, Xi'an Jiaotong University,
Xi'an 710049, China
(e-mail: qiyangguo@stu.xjtu.edu.cn; ruikang.zhong@xjtu.edu.cn;
wlzhang@mail.xjtu.edu.cn).}
\thanks{Xidong Mu is with the Centre for Wireless Innovation (CWI),
Queen's University Belfast, Belfast BT3 9DT, U.K.
(e-mail: x.mu@qub.ac.uk).}
\thanks{Hyundong Shin is with the Department of Electronics and
Information Convergence Engineering, Kyung Hee University,
Giheung-gu, Yongin-si, Gyeonggi-do 17104, Republic of Korea
(e-mail: hshin@khu.ac.kr).}
\thanks{Corresponding author: Ruikang Zhong.}
}



\maketitle

\begin{abstract}
Although artificial intelligence (AI) models have 
become an important enabler for the integrated sensing and 
communications (ISAC) system, the application of AI-enabled 
signal processing and decision-making introduces considerable 
additional inference latency, challenging the real-time processing 
capability of AI-native ISAC systems. In this article, we first 
characterize the latency model of an AI-native ISAC system from 
an end-to-end perspective. Based on the proposed latency model,  
several representative low-latency design strategies are discussed. 
We then investigate efficient sequence-modeling architectures for 
low-latency channel state information (CSI) sensing. A CSI-based 
sensing framework is developed to analyze the impact of neural 
network architectures on inference efficiency and sensing 
performance. 
Extensive experiments on CSI-based localization 
tasks demonstrate that, compared with the conventional Transformer 
architecture, Mamba-based efficient sequence-modeling methods 
can effectively reduce inference latency while maintaining high 
localization accuracy across different CSI input dimensions, 
thereby achieving a more favorable accuracy--latency tradeoff.
The results highlight the importance of low-latency model design for 
enabling efficient and real-time AI-native ISAC systems in future 
6G networks.
\end{abstract}

\section{Introduction}

\IEEEPARstart{I}{ntegrated} sensing and communications (ISAC) has been
recognized as a key enabling technology for future sixth-generation
(6G) wireless networks, where sensing and communication functionalities
are integrated into a unified framework to improve spectral efficiency
and resource utilization~\cite{ref1}. By jointly supporting communication
and environmental sensing, ISAC provides a foundation for a variety of
emerging wireless applications~\cite{ref1}. However, the highly dynamic
and complex wireless environments in ISAC systems introduce significant
challenges in signal processing, including channel state information
(CSI) acquisition, sensing inference, beamforming optimization, and
resource allocation~\cite{ref2}. To address these challenges, artificial
intelligence (AI)-based approaches have been increasingly investigated
in ISAC systems~\cite{ref2}. Representative AI-based physical-layer
applications include model-driven deep unfolding for RIS-aided mmWave
channel estimation~\cite{ref3} and deep learning for massive MIMO CSI
feedback~\cite{ref4}.

Recent studies have further demonstrated that AI can be embedded into
different stages of the ISAC processing chain. For channel acquisition
and updating, the authors of~\cite{ref5} proposed a learning-based
framework that adaptively determines whether communication and radar CSI
should be re-estimated or predicted, thereby reducing unnecessary CSI
estimation operations. Beyond individual processing modules, the authors
of~\cite{ref6} integrated sensing, communication, and AI within a THz
framework, where AI techniques are employed to support sensing prediction
and communication control. These studies illustrate the growing role of
AI in channel processing, sensing prediction, and joint
sensing-communication optimization.

Despite the promising performance achieved by AI-enabled ISAC methods,
computational complexity and inference latency remain important concerns
for practical deployment~\cite{ref2}. Some recent studies have also begun
to explicitly consider computational efficiency in AI-assisted ISAC
design. For example, the authors of~\cite{ref7} developed a deep-unfolding
hybrid beamforming framework for joint communication and sensing,
reducing the computational burden of conventional iterative optimization
while retaining the underlying model structure. These studies have
demonstrated the potential of AI-assisted designs for improving
computational efficiency in ISAC systems. Building on these efforts,
further investigation of low-latency AI architectures from a broader
end-to-end ISAC perspective remains an important research direction.

Various deep learning architectures have been investigated for wireless
intelligence, including deep neural networks (DNNs), convolutional neural
networks (CNNs), recurrent neural networks (RNNs), graph neural networks
(GNNs), and Transformer-based models~\cite{ref8}. DNN-based methods
provide flexible nonlinear mapping capability, while CNN-based approaches
are effective in extracting local spatial features~\cite{ref8}. Recurrent
architectures such as RNNs, long short-term memory (LSTM) networks, and
gated recurrent unit (GRU) networks can capture sequential dependencies,
but their recurrent computation limits parallel processing efficiency
for long sequences~\cite{ref9}. GNN-based methods can model interactions
among users, antennas, and other wireless entities through graph message
passing, although their computational overhead depends on graph structure
and message-passing operations~\cite{ref10}. Transformer-based
architectures provide powerful global representation capability through
self-attention~\cite{ref11}. However, standard self-attention exhibits
quadratic computational and memory complexity with respect to sequence
length, which can become a significant bottleneck when processing
high-dimensional CSI representations~\cite{ref12}.
Table~\ref{tab:ai_architectures} summarizes representative AI
architectures for wireless intelligence in terms of their applications,
feature-modeling mechanisms, strengths, limitations, and computational
complexity.

Existing studies mainly focus on algorithmic
performance or task-specific optimization,
while the end-to-end latency introduced by
AI processing has received comparatively
less attention. To address this issue,
we first analyze the latency components
of AI-native ISAC systems and discuss
representative low-latency design strategies.
We then investigate the effects of different
sequence-modeling architectures on sensing
performance and inference efficiency through
a CSI localization case study.
This article emphasizes inference efficiency in
latency-sensitive ISAC applications.
Specifically, we investigate the potential
of efficient sequence modeling to reduce
computational overhead while maintaining
localization performance.

Experimental results show that Mamba-based
sequence modeling achieves lower localization
errors than the evaluated Transformer baseline
across five CSI configurations, while
substantially reducing inference latency
and GPU memory consumption for larger inputs.
These results demonstrate a favorable
tradeoff between sensing performance
and inference efficiency.

\begin{table*}[!t]
\caption{Comparison of Representative AI Architectures for Wireless Intelligence, Where $L$ Denotes the Input Sequence Length}
\label{tab:ai_architectures}
\centering
\footnotesize

\begin{tabular}{
p{0.07\textwidth}
p{0.17\textwidth}
p{0.16\textwidth}
p{0.16\textwidth}
p{0.18\textwidth}
p{0.13\textwidth}}
\hline

\textbf{Model} &
\textbf{Representative Applications} &
\textbf{Feature Modeling Mechanism} &
\textbf{Strength} &
\textbf{Limitation} &
\textbf{Computational Complexity} \\
\hline

DNN &
Channel estimation, signal detection, optimization &
Nonlinear mapping &
Simple and effective &
Potentially high parameter count &
Depends on architecture \\

CNN &
Beam selection, localization, CSI reconstruction &
Spatial convolution &
Extracts spatial features &
Limited long-range dependency modeling &
Depends on convolution \\

RNN &
Channel prediction, temporal processing &
Recurrent modeling &
Captures temporal features &
Poor parallel efficiency &
$O(L)$ \\

LSTM &
Channel prediction, mobility modeling, sensing &
Memory and gating mechanism &
Learns long-term dependencies &
High sequential overhead &
$O(L)$ \\

GRU &
Channel prediction, beam tracking &
Gated recurrent modeling &
Lightweight temporal modeling &
Sequential computation &
$O(L)$ \\

GNN &
Beamforming, resource allocation, multi-user ISAC &
Graph message passing &
Models relational features &
Graph construction overhead &
Depends on graph size \\

Transformer &
CSI feedback, sensing inference, localization &
Self-attention &
Global feature modeling &
High complexity and memory cost &
$O(L^2)$ \\

SSM/Mamba &
CSI representation, localization, sensing inference &
Selective state-space modeling &
Efficient long-sequence modeling &
Limited validation in wireless applications &
$O(L)$ \\

\hline
\end{tabular}
\end{table*}


\section{Latency Requirements and Budget Analysis}

As AI is increasingly embedded into ISAC systems, system latency can no
longer be characterized solely by conventional transmission and
signal-processing delays. AI-enabled functions introduce additional
operations, including data preparation, neural-network inference,
decision generation, and control execution, which may consume a
considerable portion of the available processing time. This section
therefore examines the latency of AI-native ISAC systems from two
complementary aspects. First, the major sources of latency are identified
along the end-to-end ISAC processing chain. Second, an end-to-end latency
perspective is introduced to characterize the impact of AI processing on
latency-sensitive ISAC services.

\subsection{Source of Latency}

In conventional ISAC systems, latency generally arises from signal
acquisition, channel access, transmission, signal processing, and system
control. With the introduction of AI, additional computational stages are
inserted into this processing chain. Wireless observations must be
converted into model-compatible representations, processed by AI models,
and then translated into sensing, communications, or control actions. AI
may be deployed at multiple stages of an ISAC system, including channel
processing, beamforming, resource allocation, localization, detection,
and other sensing functions. Consequently, an AI-native ISAC system may
contain multiple intelligent modules rather than a single inference
process, introducing additional latency across the end-to-end workflow.

As shown in Fig.~\ref{fig:latency}, compared with conventional ISAC,
AI-native ISAC introduces additional latency components associated with
data preparation, AI inference, and decision delivery or execution along
the end-to-end processing chain.

\begin{itemize}

\item \textbf{Data acquisition and preparation latency:}
Wireless observations such as CSI, radar echoes, or received signals
must be collected and transformed into model-compatible inputs through
synchronization, normalization, segmentation, or representation
transformation.

\item \textbf{AI inference latency:}
Inference includes feature extraction, sequence or spatial modeling, and
decision generation. Its latency depends on the network architecture,
model size, input resolution, token sequence length, hardware platform,
and implementation efficiency.

\item \textbf{Decision delivery and execution latency:}
Model outputs must be transferred to the corresponding system modules
and converted into practical actions, such as beam adjustment, resource
reconfiguration, or sensing-result updates, introducing additional
interface and execution delays.

\end{itemize}

More importantly, these latency components can accumulate when multiple
AI-enabled functions are executed sequentially or interactively. Even if
the latency of each individual model is moderate, their combined overhead
may consume a substantial portion of the available channel or sensing
interval. Therefore, AI-native ISAC latency should be evaluated from an
end-to-end perspective rather than by considering isolated inference time
alone.

\subsection{Positioning Latency Requirements and Budget Analysis}

\begin{figure*}[!t]
    \centering
    \includegraphics[width=0.75\textwidth]{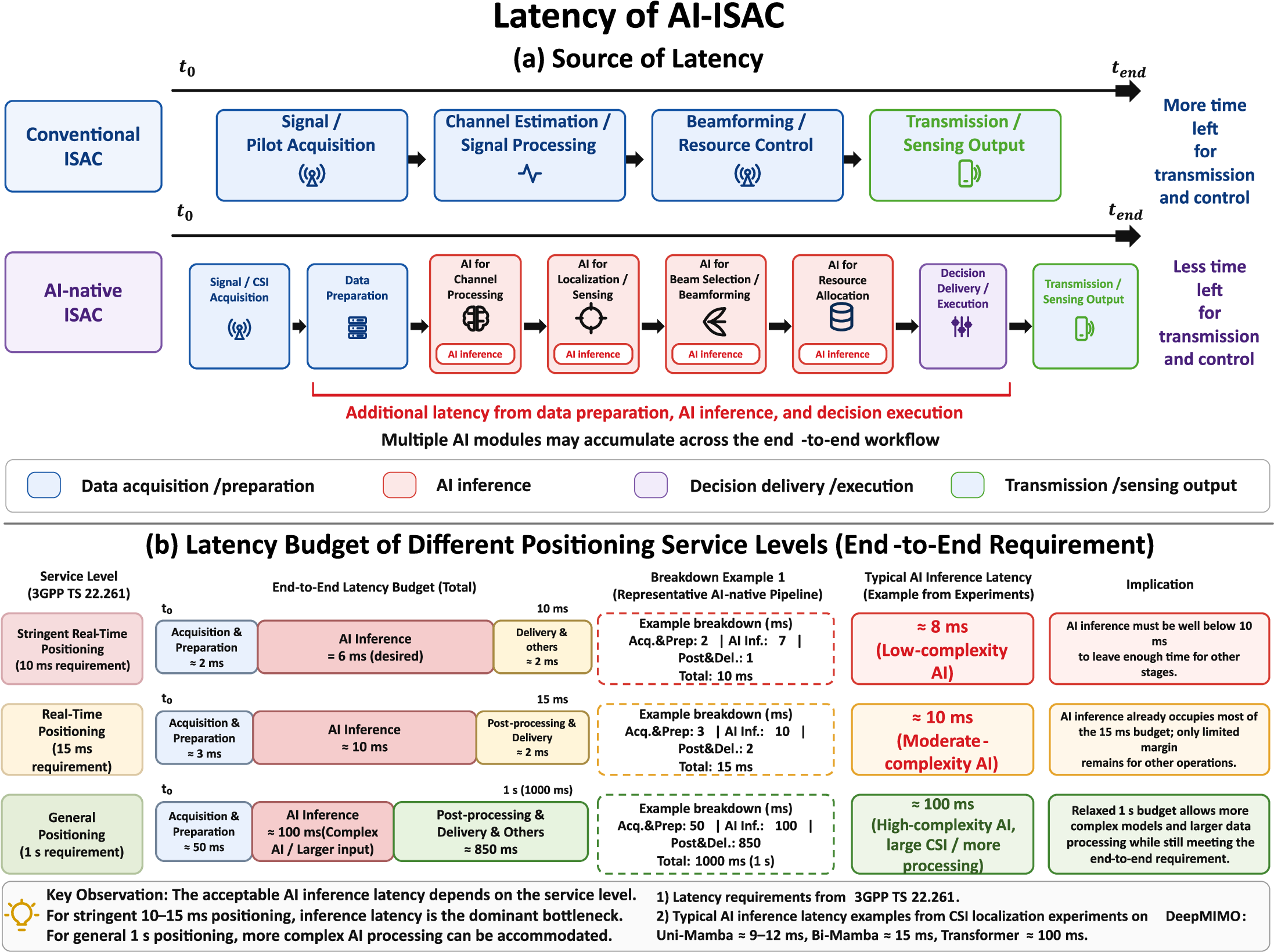}
    \caption{Illustrative end-to-end latency budget allocation
for conventional and AI-native ISAC systems under different
positioning service requirements. The numerical allocations
are illustrative rather than measured end-to-end delays.}

    \label{fig:latency}
\end{figure*}

The latency requirement for positioning cannot be represented by a
single universal threshold, since different positioning services impose
different timing constraints. According to 3GPP TS~22.261
\cite[Table~7.3.2.2-1]{ref13}, several 5G positioning service levels
specify a positioning service latency of 1~s, while more stringent levels
require 15~ms or 10~ms. As summarized in Fig.~\ref{fig:latency}, the
impact of AI inference therefore depends strongly on the available
end-to-end service latency budget.

Importantly, these latency requirements refer to the complete positioning
service rather than neural-network inference alone. Signal acquisition,
input construction, preprocessing, result delivery, and subsequent system
operations must all be completed within the same latency budget.
Therefore, the allowable inference time should be substantially smaller
than the total service latency.

For latency-sensitive positioning services, AI inference must occupy only
a fraction of the total latency budget. For example, if the end-to-end
positioning latency requirement is 10~ms, an AI model requiring nearly
10~ms for inference would leave almost no time for signal acquisition,
preprocessing, and result delivery. Even under a 15~ms requirement, an
inference latency of approximately 10--12~ms leaves only a very limited
margin for signal acquisition, preprocessing, and result delivery. In
contrast, such inference latency represents only a small fraction of a
relaxed 1~s positioning budget. Therefore, sub-10-ms inference is a
desirable target for stringent positioning services, although the
remaining latency budget must still accommodate acquisition,
preprocessing, and result delivery.

\section{Light-Weight AI Models for Low-Latency ISAC}
\label{sec:lightweight}

Building on the latency decomposition and service-level requirements
discussed in Section~II, lightweight AI design is important for
reducing processing overhead and meeting stringent ISAC latency
constraints. As summarized in Fig.~\ref{fig:framework}, such design
can improve efficiency across semantic transmission, channel
processing, and sensing inference. In this article, lightweight
AI design encompasses model size, computational overhead, and
memory requirements, which are characterized by parameter count,
inference latency, and memory consumption, respectively. These
metrics are evaluated separately in the localization case study
to distinguish model complexity from practical inference
efficiency. This section discusses representative low-latency
design strategies for these operations.

\subsection{AI-Enabled Semantic Transmission}
\label{subsec:semantic}

\begin{figure*}[!t]
    \centering
    \includegraphics[width=0.75\textwidth]{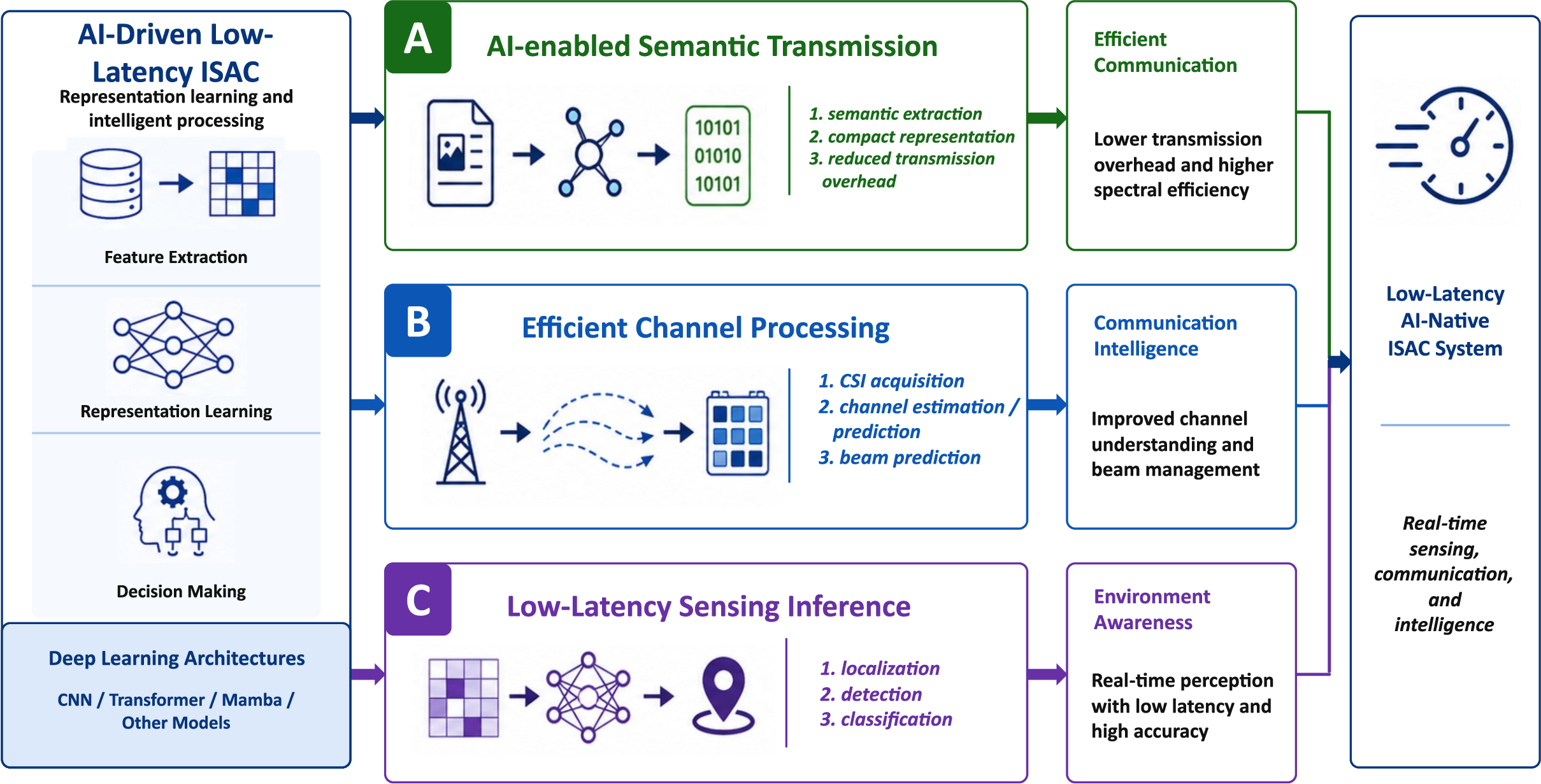}
    \caption{AI-driven low-latency ISAC framework integrating AI-enabled semantic transmission, efficient channel processing, and low-latency sensing inference for real-time sensing, communication, and intelligence.}
    \label{fig:framework}
\end{figure*}

As illustrated in the semantic-transmission branch of
Fig.~\ref{fig:framework}, latency reduction can be achieved by jointly
reducing the transmitted information volume and the computational
overhead of semantic encoding and decoding. Conventional bit-oriented
communication systems typically rely on predefined source and channel
coding schemes for reliable transmission. In contrast, AI-enabled
semantic transmission uses learned encoders and decoders to extract and
recover task-relevant representations, thereby reducing the amount of
information that needs to be transmitted over the wireless channel.

However, semantic encoding and decoding are directly involved in the
end-to-end communication process and introduce additional neural-network
computation. This overhead becomes more significant for high-dimensional
sources such as images, speech, and video, where feature extraction and
reconstruction may require substantial processing. Therefore, reducing
the transmitted data volume does not necessarily lead to lower end-to-end
latency. Low-latency semantic transmission should therefore jointly
consider communication and computation overhead. Compact semantic
representations can reduce transmission cost, while lightweight encoders
and decoders, model compression, efficient feature extraction, and
adaptive inference can limit the additional processing latency.

\subsection{Efficient AI-Based Channel Processing}
\label{subsec:channel-processing}

CSI must be updated in a timely manner to support beamforming, resource
allocation, and sensing operations, particularly in rapidly varying
wireless environments. The first latency challenge arises from CSI
acquisition itself. Before AI processing, channel observations must first
be obtained through pilot transmission, channel sounding, or beam
training. In massive MIMO and hybrid beamforming systems, limited RF
chains may require multiple training intervals or repeated measurements
to acquire high-dimensional CSI. Therefore, AI processing may follow or
be integrated with the channel-acquisition procedure, making both
acquisition and intelligent processing relevant to the overall latency.

The second latency challenge is associated with the limited validity
period of CSI. When AI models are introduced into channel estimation or
prediction, frequent CSI updates may require repeated neural-network
inference, causing considerable processing overhead. More importantly,
if channel acquisition and AI inference occupy a significant portion of
the channel validity interval, the resulting CSI may already become
outdated before it is used for subsequent beamforming or resource
allocation.

The third challenge is the increasing dimensionality of CSI. In massive
MIMO and wideband systems, the channel is represented across large
antenna arrays and multiple frequency components, resulting in
increasingly large input dimensions. When such high-dimensional CSI is
directly used as the input of an AI model, the computational cost of
feature extraction and representation learning can increase
substantially, leading to longer inference latency and higher memory
consumption.

Overall, AI-based channel processing faces three major latency issues:
CSI acquisition overhead, repeated processing caused by channel
variation, and the computational burden of high-dimensional CSI.
Efficient pilot design, partial measurements, channel prediction,
compact CSI representations, and lightweight sequence-modeling
architectures can jointly reduce the time required to acquire and process
channel information. As shown in Fig.~\ref{fig:framework}, efficient
channel processing can be supported by reducing unnecessary channel
updates and employing lightweight models for high-dimensional CSI
processing.

\subsection{Low-Latency Sensing Inference}
\label{subsec:sensing-inference}

For sensing inference, Fig.~\ref{fig:framework} highlights efficient
sequence modeling and lightweight inference architectures as key
approaches for reducing AI-induced processing latency. Building on the
discussion of efficient channel processing, sensing inference represents
the next latency-critical stage, where acquired wireless observations
are further processed to generate sensing results. AI models can map CSI
and other received measurements to localization, detection, or
classification outputs, but neural-network inference also introduces
additional computational overhead into the sensing pipeline.


The choice of sequence-modeling architecture is therefore particularly
important for CSI-based sensing. As the CSI dimension increases, the
resulting representation may contain increasingly long token sequences,
and the computational cost of processing these sequences depends
strongly on the backbone architecture.

Efficient sequence modeling is therefore essential
for processing high-dimensional CSI while balancing localization
accuracy, inference latency, and memory consumption.
Among these strategies, this article focuses on efficient sequence
modeling for high-dimensional CSI processing and low-latency sensing
inference.

Overall, the effectiveness of low-latency AI
strategies depends on the target ISAC application.
Semantic transmission can reduce communication overhead but
introduces encoding and decoding costs.
AI-based channel processing can reduce unnecessary CSI updates,
although its effectiveness depends on channel predictability.
Efficient sensing inference can reduce the processing overhead
of high-dimensional observations, but model simplification may
affect sensing accuracy.
Therefore, low-latency ISAC design should jointly consider
latency requirements, computational resources, and sensing
performance.

\section{Case Study: Low-Latency Localization}
\label{sec:case-study}

To further investigate the latency challenges of high-dimensional CSI
sensing, we consider CSI-based localization as a representative ISAC
sensing task. This case study specifically evaluates the efficient
sequence-modeling strategy discussed in Section~\ref{sec:lightweight}
for high-dimensional CSI processing and low-latency sensing inference.
The objective is to learn the mapping between wireless channel
observations and user positions, while examining whether efficient
sequence-modeling architectures can reduce inference overhead without
substantially degrading localization performance.

Inspired by WiMamba~\cite{ref14}, which demonstrates the potential of
Mamba architectures for wireless channel representation learning, we
further investigate Mamba-based sequence modeling for low-latency CSI
localization.

Beyond WiMamba's focus on transferable wireless
channel representations, this study examines two Mamba-based
backbones for latency-sensitive CSI localization: Uni-Mamba,
which employs unidirectional processing to prioritize inference
efficiency, and Bi-Mamba, which uses two 128-dimensional
directional branches (2$\times$128) with feature concatenation
and linear projection to investigate the accuracy-efficiency
tradeoff of bidirectional modeling.

Specifically, Transformer, unidirectional Mamba
(Uni-Mamba), and bidirectional Mamba (Bi-Mamba) are compared in terms of
localization accuracy and inference latency. Through this case study, we
evaluate whether efficient sequence modeling can alleviate the inference
bottleneck discussed in Section~\ref{sec:lightweight} and provide a more
favorable balance between sensing performance and computational
efficiency.

\subsection{Experiment and Data Processing}
\label{subsec:experiment}

The proposed framework is evaluated using the DeepMIMO dataset
\cite{ref15}, which provides realistic wireless channel data generated
from ray-tracing-based propagation simulations.
Specifically, 10,000 user samples are selected
from the o1\_3p5 scenario and randomly divided into
8,000 training, 1,000 validation, and 1,000 test samples
using a fixed seed of 42. 
The same user locations and data partitions
are maintained across all five CSI dimensions:
$32\times256$, $32\times512$, $64\times512$,
$96\times512$, and $128\times512$.

In this study, CSI realizations are used as the input observations,
while the corresponding user locations are used as sensing labels.
Before being processed by the neural network, the real and imaginary
components of the CSI are separated and converted into a real-valued
representation. The CSI is normalized using
the training-set root-mean-square (RMS) value.
The resulting channel data are then divided into
$4\times4$ patches.
Each patch is flattened and projected into an embedding space,
forming a sequence of CSI tokens that can be processed by the
selected sequence-modeling backbone. The generated token sequence
is subsequently fed into Transformer, Uni-Mamba, or Bi-Mamba.
The backbone extracts channel representations from the CSI tokens,
and the resulting features are used to estimate the
two-dimensional user position.

All models are trained in a supervised manner
using paired CSI and user-location samples.
User coordinates are standardized using
training-set statistics, and the mean squared
error in the normalized coordinate space
is used as the training loss.
Localization performance is evaluated using
the mean two-dimensional Euclidean distance
in meters.

For a fair comparison, the three architectures
follow identical data preprocessing and
training procedures and are trained from scratch
for 200 epochs. AdamW is employed with an
initial learning rate of $5\times10^{-5}$,
weight decay of $10^{-4}$, and a training
batch size of 4. Cosine annealing is used
without early stopping. The checkpoint
with the lowest validation localization
error is selected for testing.

Inference latency and GPU memory consumption are evaluated on a single NVIDIA RTX PRO 5000 Blackwell GPU using PyTorch 2.11.0 and CUDA 12.8, with a batch size of 8 and FP32 precision. After 10 warm-up iterations, the mean latency of 100 forward passes is recorded using CUDA events with GPU synchronization. The latency measurement includes input projection, backbone processing, feature pooling, and the localization prediction head, while excluding CPU-side CSI tokenization and host-to-device data transfer. Peak allocated GPU memory is measured using PyTorch CUDA memory statistics and reported in MB, together with the relative memory reduction compared with the Transformer baseline. All reported inference latencies correspond to the processing time of a complete batch of eight samples, rather than the latency of an individual request.
\par

\subsection{Model Design}
\label{subsec:model-design}

\begin{figure*}[!t]
    \centering
    \includegraphics[width=\textwidth]{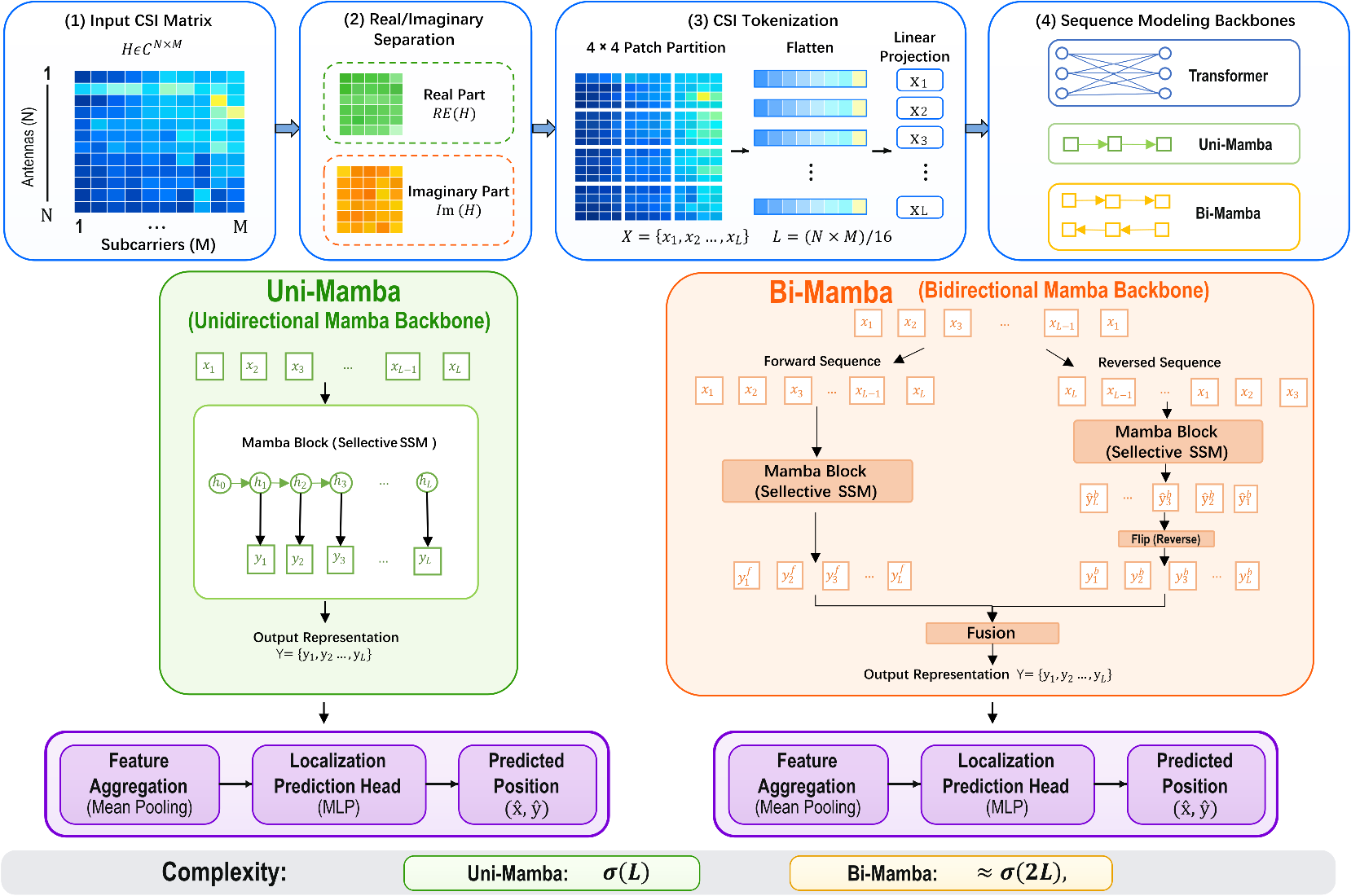}
    \caption{Overall architecture of the CSI localization framework with Transformer, Uni-Mamba, and Bi-Mamba backbones.}
    \label{fig:localization-framework}
\end{figure*}

The CSI localization framework is designed to examine how different
sequence-modeling architectures affect the latency and efficiency of
AI-based sensing inference. As illustrated in
Fig.~\ref{fig:localization-framework}, the framework consists of three
main components: CSI tokenization, a sequence-modeling backbone, and a
localization prediction head. Following the preprocessing procedure
described above, each CSI sample is divided into fixed-size
$4\times4$ patches and converted into a sequence of embedded tokens.

With a fixed patch size, the sequence length increases as the number of
antenna elements or subcarriers grows.
This enables a consistent comparison of different
sequence-modeling backbones across the evaluated
CSI configurations.

Each $4\times4$ CSI patch contains 32 real-valued
features, which are projected into a
128-dimensional embedding space.
All three sequence-modeling backbones consist
of 12 layers. The Transformer baseline contains
2.52--2.98 million parameters, depending on
the CSI input dimension, while Uni-Mamba and
Bi-Mamba contain approximately 2.45 million
and 4.03 million parameters, respectively.
The Transformer baseline employs a fixed-residual encoder with explicitly computed self-attention matrices.

Unlike natural-language or temporal sequences, CSI representations
generally describe spatial-frequency channel characteristics and do not
exhibit an inherent causal order. This characteristic motivates the
investigation of both unidirectional and bidirectional sequence
modeling, while Transformer serves as the attention-based baseline for
comparison. The output representations generated by the three backbones
are subsequently passed to the same localization prediction head to
estimate the two-dimensional user position. By keeping the
tokenization procedure and prediction head unchanged, the comparison
focuses specifically on the effect of the sequence-modeling backbone.

\subsubsection{Unidirectional Mamba Backbone}

The proposed Uni-Mamba backbone is designed to reduce the inference
overhead of CSI sequence modeling while preserving sufficient
representation capability for localization. Unlike Transformer, which
models global dependencies through pairwise self-attention among all CSI
tokens, Mamba relies on a selective state-space mechanism to propagate
and update information along the token sequence. This avoids the
explicit construction of token-to-token attention maps and allows the
computational cost to scale approximately linearly with the sequence
length.

In the proposed framework, Uni-Mamba processes the CSI tokens in a
single scanning direction. The hidden state progressively aggregates
information from previously processed tokens and selectively preserves
task-relevant channel features. At the same time, the single-direction
design introduces a potential limitation. CSI tokens represent
spatial-frequency channel structures rather than naturally causal
temporal observations, and the ordering introduced by patch
tokenization does not necessarily imply a physical forward dependency.
As a result, information available later in the token sequence cannot
directly contribute to the representation of earlier tokens during
unidirectional processing. This motivates the development of the
bidirectional variant described next.

\subsubsection{Bidirectional Mamba Backbone}

To improve the representation of non-causal CSI structures, we further
design a bidirectional Mamba backbone. CSI contains spatial- and
frequency-domain correlations that may extend across different regions
of the channel matrix, while the token sequence itself is generated
through an artificial scanning order. Therefore, relying on only one
processing direction may not fully exploit the contextual relationships
among CSI tokens.

The proposed Bi-Mamba architecture employs two Mamba branches operating
in opposite directions. One branch processes the CSI token sequence in
its original order, while the other processes the reversed sequence.
In this way, the two branches capture complementary contextual
information from different scanning directions. Their extracted
representations are subsequently fused to form a more comprehensive CSI
feature representation before localization prediction.

Specifically, Bi-Mamba employs two
128-dimensional directional branches (2$\times$128).
The forward and reverse features are concatenated
along the feature dimension and projected back to
128 dimensions through a linear layer within each
bidirectional layer.

The additional branch inevitably increases computational and memory
overhead compared with Uni-Mamba. However, the overall
sequence-modeling process still retains the linear-scaling characteristic
of Mamba with respect to sequence length, avoiding the quadratic token
interaction required by Transformer self-attention. Bi-Mamba is
therefore introduced not as the most lightweight design, but as an
enhanced variant for investigating whether richer bidirectional context
can improve localization accuracy while maintaining a more favorable
efficiency profile than attention-based sequence modeling.

For all three backbone architectures, the resulting sequence
representations are aggregated and passed to the same localization
prediction head to estimate the two-dimensional user position. The
tokenization procedure, prediction head, and training objective are kept
unchanged across the compared models. Therefore, the observed
performance differences primarily reflect the characteristics of the
sequence-modeling backbone itself rather than differences in the
surrounding network structure.

\subsection{Numerical Results}
\label{subsec:numerical-results}

\begin{figure}[!t]
    \centering
    \includegraphics[width=\columnwidth]{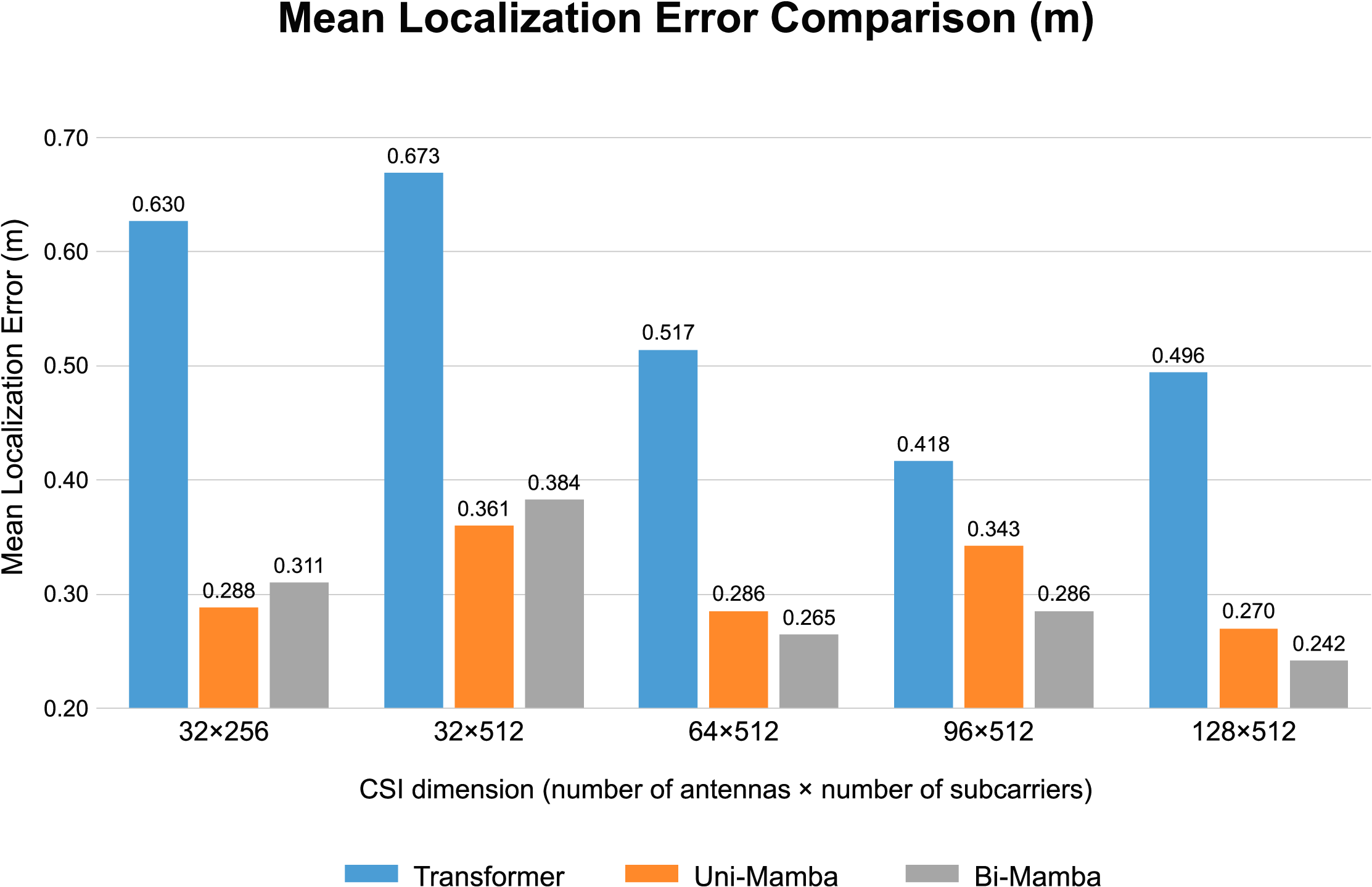}
    \caption{Localization accuracy of Transformer, Uni-Mamba, and Bi-Mamba under different CSI dimensions.}
    \label{fig:accuracy}
\end{figure}

As shown in Fig.~\ref{fig:accuracy}, the three architectures are evaluated in terms of localization accuracy under five CSI configurations ranging from $32\times256$ to $128\times512$. Both Mamba-based architectures achieve lower localization errors than the evaluated Transformer baseline across all five configurations, while exhibiting different advantages at different CSI input sizes. For the smaller CSI inputs of $32\times256$ and $32\times512$, Uni-Mamba achieves the lowest localization errors of 0.2885 m and 0.3609 m, respectively. In contrast, Bi-Mamba performs best at $64\times512$, $96\times512$, and $128\times512$, with corresponding errors of 0.2646 m, 0.2858 m, and 0.2420 m. At $128\times512$, Bi-Mamba reduces the localization error by 51.25\% compared with Transformer (0.4964 m). These results indicate that Uni-Mamba provides better localization accuracy for the smaller evaluated CSI inputs, whereas Bi-Mamba is more accurate for the larger ones. Notably, localization accuracy does not improve monotonically with increasing CSI dimensions. With fixed-size CSI patches, increasing the input dimensions also changes the token sequence length and, in some configurations, the frequency-domain representation of each patch. Thus, larger CSI inputs do not necessarily yield higher localization accuracy under the evaluated training settings. These observations highlight the need to jointly consider CSI dimensionality, localization accuracy, and inference cost in practical deployment.

\begin{figure}[!t]
    \centering
    \includegraphics[width=\columnwidth]{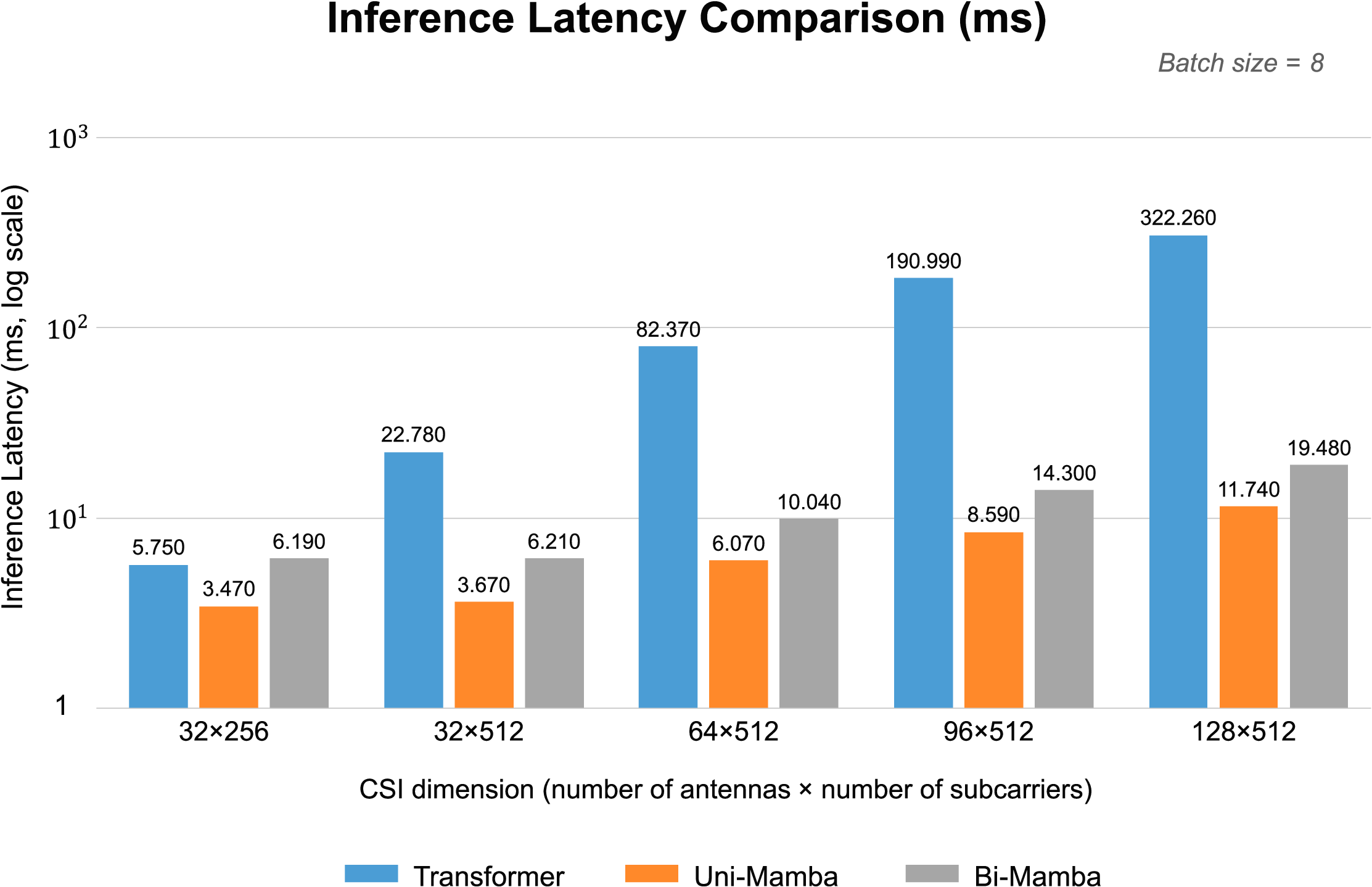}
   
\caption{Localization inference latency of Transformer, Uni-Mamba, and Bi-Mamba under different CSI dimensions.}

    \label{fig:latency-results}
\end{figure}

As shown in Fig.~\ref{fig:latency-results}, the inference latency of the three architectures exhibits different scaling behaviors as the CSI dimensions increase. At $32\times256$, Transformer, Uni-Mamba, and Bi-Mamba require 5.75 ms, 3.47 ms, and 6.19 ms per batch, respectively. At $64\times512$, the corresponding latencies increase to 82.37 ms, 6.07 ms, and 10.04 ms. When the CSI dimension reaches $128\times512$, Transformer requires 322.26 ms, whereas Uni-Mamba and Bi-Mamba require only 11.74 ms and 19.48 ms, respectively. At the largest CSI dimension, Uni-Mamba and Bi-Mamba achieve speedups of 27.45$\times$ and 16.54$\times$ over Transformer, respectively. These results demonstrate that Mamba-based architectures offer improved inference-latency scalability as the CSI dimension increases. Uni-Mamba consistently achieves the lowest inference latency across all five evaluated CSI configurations.
\par

A similar trend is observed in GPU memory usage. At $128\times512$, the peak allocated GPU memory of Transformer, Uni-Mamba, and Bi-Mamba is 12,408.5 MB, 182.5 MB, and 233.0 MB, respectively. Compared with the evaluated Transformer baseline, Uni-Mamba and Bi-Mamba reduce peak GPU memory consumption by 98.53\% and 98.12\%, respectively. The corresponding memory requirements of the two Mamba variants are only approximately 1.47\% and 1.88\% of that of Transformer. Although Bi-Mamba introduces additional memory overhead relative to Uni-Mamba, both Mamba architectures exhibit substantially lower peak GPU memory consumption than the explicitly implemented Transformer baseline for high-dimensional CSI. These measurements refer to model-forward GPU memory allocation and do not represent the memory requirements of the complete sensing pipeline. \textcolor{black}{Overall, Uni-Mamba provides the highest inference efficiency, while Bi-Mamba achieves better localization accuracy at larger CSI input dimensions.} Although Bi-Mamba has more parameters than Transformer, it exhibits substantially lower inference latency and GPU memory consumption for high-dimensional CSI under the evaluated implementation. These results indicate that parameter count alone cannot determine inference efficiency. Uni-Mamba is more suitable when inference latency and memory consumption are the primary constraints, whereas Bi-Mamba is preferable when localization accuracy at larger CSI dimensions is prioritized.
\par

\section{Conclusion}

This article investigated low-latency AI-native ISAC from both system and architecture perspectives. We analyzed the latency introduced by AI processing from an end-to-end viewpoint and discussed low-latency design strategies for semantic transmission, channel processing, and sensing inference. A CSI localization case study compared Transformer, Uni-Mamba, and Bi-Mamba across five CSI configurations. The results show that both Mamba-based architectures achieve lower localization errors than Transformer while substantially reducing inference latency and GPU memory consumption at larger CSI dimensions. Uni-Mamba provides higher inference efficiency, whereas Bi-Mamba achieves better localization accuracy at larger CSI dimensions, highlighting the trade-off between sensing accuracy and inference efficiency.

The localization experiments focus on a single DeepMIMO scenario, and the reported latency covers model inference rather than the complete end-to-end sensing process. Future work will evaluate these architectures across different wireless environments and investigate end-to-end latency on practical ISAC platforms.

\end{document}